\documentclass[9pt,twocolumn,twoside]{opticajnl}
\journal{opticajournal} % use for journal or Optica Open submissions

\setboolean{shortarticle}{true}
\usepackage{lineno}
\usepackage[utf8]{inputenc}  % Pour l'encodage du fichier (inutile sur les moteurs modernes comme XeLaTeX ou LuaLaTeX)
\usepackage[T1]{fontenc}      % Pour la bonne gestion des caractères accentués

\title{Experimental Characterization of the Roughness and Incoherent Scattering of an All-Dielectric Metasurface}

\author[1,*]{Michel Lequime}
\author[1]{Edith Hartmann}
\author[1]{Alexandra Carrez}
\author[1]{Claude Amra}
\author[1]{Myriam Zerrad}

\affil[1]{Aix Marseille Université, CNRS, Centrale Méditerranée, Institut Fresnel, Marseille, France}

\affil[*]{michel.lequime@fresnel.fr}

\begin{abstract}
We present the results of the experimental characterization of the roughness and incoherent scattering of a silicon-on-silica metasurface with a centimeter-size scale that acts only on the polarization state of light. We provide a comparison with a non-structured silicon-on-silica layer. These results allow us to identify some characteristics of the structuring process, as well as its influence on scattering losses.
\end{abstract}

\setboolean{displaycopyright}{false} % Do not include copyright or licensing information in submission.

\begin{document}

\maketitle
\vspace*{0.01cm}
\\ 
In less than 20 years, the concept of metasurfaces has evolved from a simple two-dimensional extension of metamaterials to a new approach for designing and fabricating optical components \cite{Yu_FlatOptics:2014,Capasso_Future:2018,Su_Advances:2018}. Arranging structurally optimized meta-atoms on a planar substrate with a subwavelength period has allowed the properties of a light beam to be manipulated locally, such as its phase \cite{Arbabi_Complete:2015,Khorasaninejad_Metalens:2016,Shrestha_Metalens:2018}, polarization state \cite{Mueller_Polarization:2017,Rubin_Polarimetry:2020,Wang_Depolarizer:2020}, spectrum \cite{Yang_Color:2020,Ke_Spectrometer:2023}, or orbital angular momentum \cite{Zhou_Vortex:2019}. The quest for minimal optical losses has led researchers in this emerging field to favor all-dielectric \cite{Genevet_Recent:2017} structures with thicknesses on the order of a micron that can be fabricated using electron beam lithography.
Initially, the focus was on exploring the potential of this concept through simple demonstrations. However, once the technology matured, researchers began comparing its performance to that of traditional systems and adopted objective quality metrics. For example, the Strehl ratio is used to evaluate meta-lenses with high numerical aperture \cite{Park_Metalens:2019,Engelberg_Limits:2020,Park_100mm:2024}. Attention then turned generally to optical losses, and in particular to minimizing absorption, the levels of which could be amplified by the presence of electrical resonances within these nanostructures \cite{Terekhov_Absorption:2019}.

This situation is reminiscent of interferential optical filters, in which the patterning of the component is axial rather than transverse and is achieved additively through the controlled deposition of materials with alternating properties rather than subtractively by etching. We find the same use of dielectric materials and concern for minimizing absorption losses, as well as the presence of enhanced electric fields, as in Fabry-Perot systems or zero-admittance layers \cite{Amra_Book:2021}. In the field of optical thin films, however, the energy balance takes into account not only reflection (R), transmission (T), and absorption (A), but also scattering (S). Scattering often proves to be the dominant loss factor once design and fabrication techniques reach maturity. In the field of metasurfaces, however, this term is often overlooked or mentioned only in a phenomenological manner to explain performance that doesn't match the predictions of theoretical approaches \cite{Dickmann_Cavity:2023, Dickmann_Losses:2023}. To date, these incoherent scattering phenomena have only been modeled for components with random structures \cite{Lalanne_Random:2025}. There is no simulation code based on a perturbative approach as there is for optical thin films \cite{Zerrad_Numerical:2016}.

\begin{figure}[H]
\centering
\fbox{\includegraphics[width=0.8\linewidth]{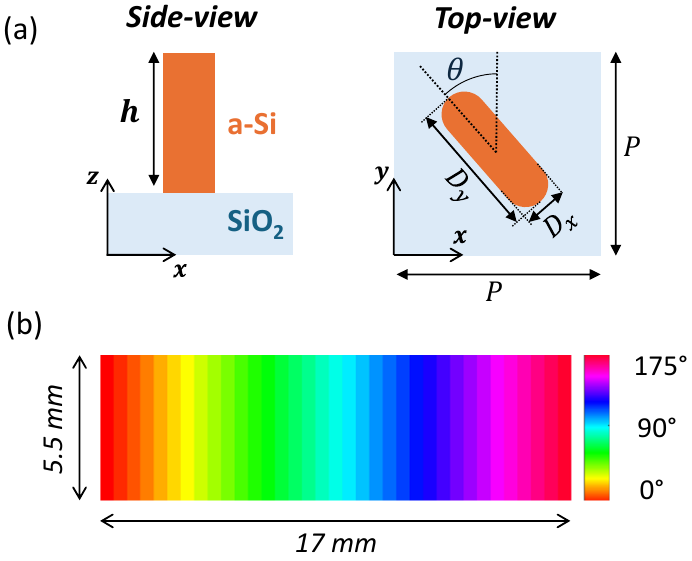}}
\caption{Schematic representation of the selected metasurface [(a) Shape of the nano-elements ; (b) Map of pillar orientations across the metasurface].}
\label{fig:Metasurface}
\end{figure}

For this reason, we decided to explore this topic by experimentally characterizing the incoherent scattering properties of an all-dielectric metasurface. We employed measurement techniques typically used for optical thin films: a roughness measurement with a 3D optical profilometer and an angle-resolved scattering measurement with a high-performance scatterometer developed by our team. The selected component is a polarization scrambler optimized at 1550 nm for imaging applications \cite{Hartmann_Scrambler:2025} and manufactured by Fraunhofer IOF in accordance with our specifications \cite{Eilenberger_Zurich:2024,Hartmann_IOF:2026}. The metasurface measures 17.7 by 5.5 mm and only affects the local state of polarization of light passing through it, with a polarization transformation that varies spatially across its surface. The structure of this component is shown in Fig. \ref{fig:Metasurface}.

The nano-element of the metasurface is a silicon rectangular pillar with rounded corners. It has a length ($D_y$) of 451 nm, a width ($D_x$) of 127 nm, and a height ($h$) of 1026 nm (see Fig. \ref{fig:Metasurface}a). These pillars are located on a 1 mm thick silica substrate with a period $P$ of 800 nm and an orientation angle $\theta$ that is constant within vertical stripes 472 µm wide aligned along the $y$-axis. The value of $\theta$ increases from 0 to 175 degrees in steps of 5 degrees (see Fig. \ref{fig:Metasurface}b). Each pillar acts as a half-wave plate at wavelength $\lambda = 1550$ nm ($n_\text{Si}=3.71$ and $n_{\text{SiO}_2}=1.45$) and therefore rotates the incident linear polarization by an angle $2\alpha$, where $\alpha$ is the angle between the incident polarization direction and the pillar’s fast axis orientation $\theta$.

\begin{figure}[h!]
\centering
\fbox{\includegraphics[width=0.9\linewidth]{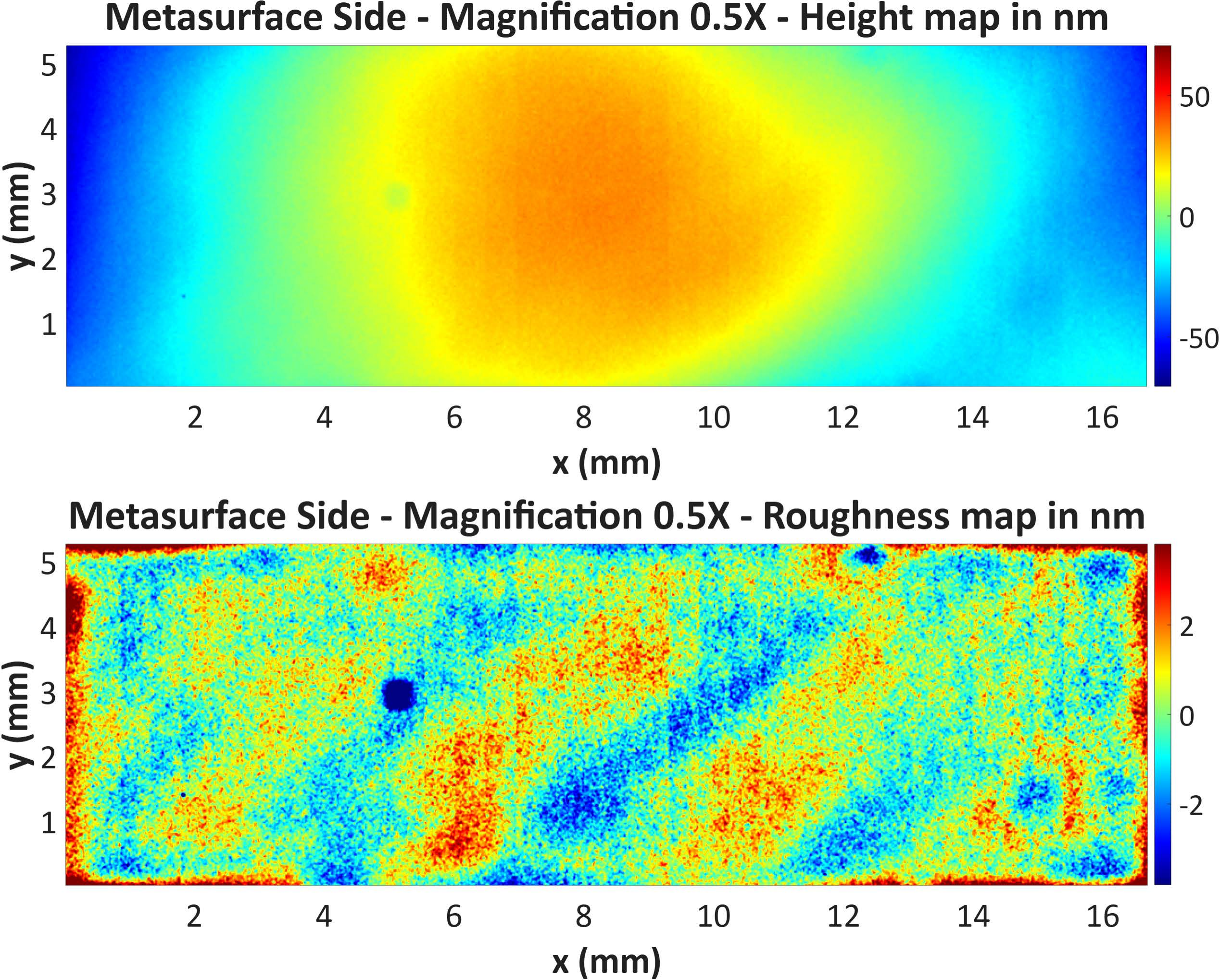}}
\caption{At the top, height map of the metasurface ; at the bottom, roughness map of the metasurface, both at a magnification of 0.5X.}
\label{fig:Height_Roughness_Maps_05X}
\end{figure}

We recorded the height profile of the metasurface with an optical profilometer (Zygo NewView 9000) at different magnifications (0.5X, 10X, 50X, and 100X). We then removed large-scale height variations (waviness) from the resulting height maps to isolate the surface roughness. We achieved this by decomposing the height profiles using orthonormal 2D-Legendre polynomials up to order 10 [see Supplement 1] and subtracting the decomposition from the recorded profiles \cite{Lequime_GRASS:2024}. Figure \ref{fig:Height_Roughness_Maps_05X} illustrates this measurement procedure for a magnification of 0.5X. At the top is the recorded height profile and at the bottom is the roughness profile after subtracting the waviness component.
The power spectral density (PSD) of the different roughness profiles $h(x, y)$, was calculated using the following equation:
\begin{equation}
\text{PSD}(\nu_x,\nu_y)=\frac{1}{S}\left|\mathcal{F}_{x,y}[h]\right|^2
\end{equation}
where $\mathcal{F}_{x,y}$ denotes the 2D Fourier transform along $x$ and $y$, $\nu_x$ and $\nu_y$ denote the corresponding spatial frequencies, and $S=L_x\times L_y$ is the area of the associated height profile map. The range of spatial frequencies covered by the PSD calculated from the height profile recorded at magnification $M$ is defined by the following equations:
\begin{equation}
\begin{aligned}
&\text{if }M=0.5\thinspace\left\{
\begin{aligned}
&\nu_{x,\text{min}}=1/L_x\text{ µm}^{-1}\\
&\nu_{y,\text{min}}=1/L_y\text{ µm}^{-1}
\end{aligned}
\right.\thinspace\nu_{xy,\text{max}}=\frac{1}{4p}\\
&\text{if }M\geqslant 10\quad\nu_{xy,\text{min}}=\frac{M}{Np}\quad\nu_{xy,\text{max}}=\frac{M}{2p}
\end{aligned}
\end{equation}
where $p$ is the size of a pixel of the CCD camera of the NewView 9000 ($p=8.7$ µm) and $N$ is the number of pixels of this camera ($N=1000$).

\begin{figure}[h!]
\centering
\fbox{\includegraphics[width=0.98\linewidth]{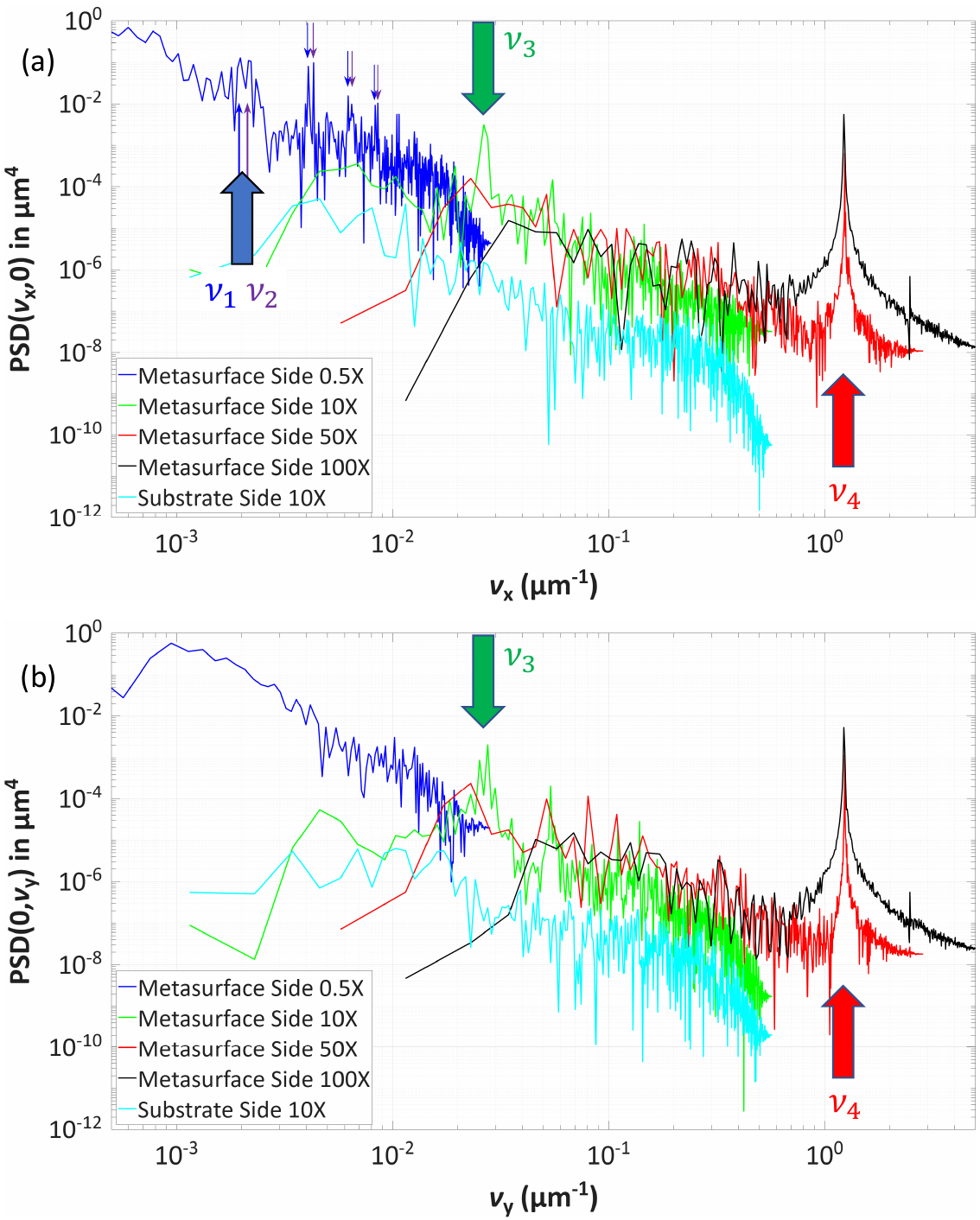}}
\caption{PSDs along the $\nu_x$ axis (top graph) and $\nu_y$ axis (bottom graph) calculated from metasurface roughness maps acquired at different magnifications (blue curve: 0.5X; green curve: 10X; red curve: 50X; black curve: 100X). Only the cyan curve corresponds to the
contribution of the substrate (magnification 10X).}
\label{fig:MS_Roughness_PSDs}
\end{figure}

As illustrated in Fig.~\ref{fig:MS_Roughness_PSDs}, the spatial frequency dependence of PSD along $\nu_x$ and $\nu_y$ axis, i.e. PSD$(\nu_x ,0)$ and PSD$(0,\nu_y)$, can be obtained in this way over a very wide range of frequencies (4 decades) and provide useful information about the difference in properties of the component along these two directions.
The red and black curves in Fig.~\ref{fig:MS_Roughness_PSDs}a exhibit a sharp peak at frequency $\nu_4=1.23$ µm$^{-1}$. This feature is also visible along the $\nu_y$ axis (see Fig.~\ref{fig:MS_Roughness_PSDs}b). This corresponds to a spatial period of 810 nm, which closely aligns with the nominal unit cell period of the metasurface ($P=800$ nm). The blue curve in Fig.~\ref{fig:MS_Roughness_PSDs}a exhibits two peaks, $\nu_1=0.00206$ µm$^{-1}$ and $\nu_2=0.00215$ µm$^{-1}$, which correspond to spatial periods of $P_1=485$ µm and $P_2=465$ µm, as well as their harmonics. These features only appear along the $\nu_x$ axis, suggesting that they originate from the vertical stripe pattern of the metasurface. Indeed, the metasurface consists of 36 vertical stripes, each approximately 472 µm wide, which is close to the periods identified in this PSD. For the moment, the splitting of this peak into two components with very similar spatial frequencies remains unexplained. Finally, a peak appears at $\nu_3$ in both directions ($\nu_x$ and $\nu_y$) at a spatial period $P_3$ of approximately 38 µm (spatial frequency of 0.0265 µm$^{-1}$). This period is directly related to the size of the elementary patch used to manufacture the metasurface. Recording the height profile of the substrate on the side opposite the metasurface at a magnification of 10 allows for comparison of the PSDs associated with these two surfaces within the same spatial frequency range (green and cyan curves). As can be seen, the patterned silicon layer has a significantly higher roughness PSD (between 50 and 100 times higher) than the bare substrate, which has an RMS roughness of about 0.16 nm in the spatial frequency range of [0.0011, 0.57] µm$^{-1}$, as defined by the 10X magnification. 

\begin{figure}[h]
\centering
\fbox{\includegraphics[width=0.85\linewidth]{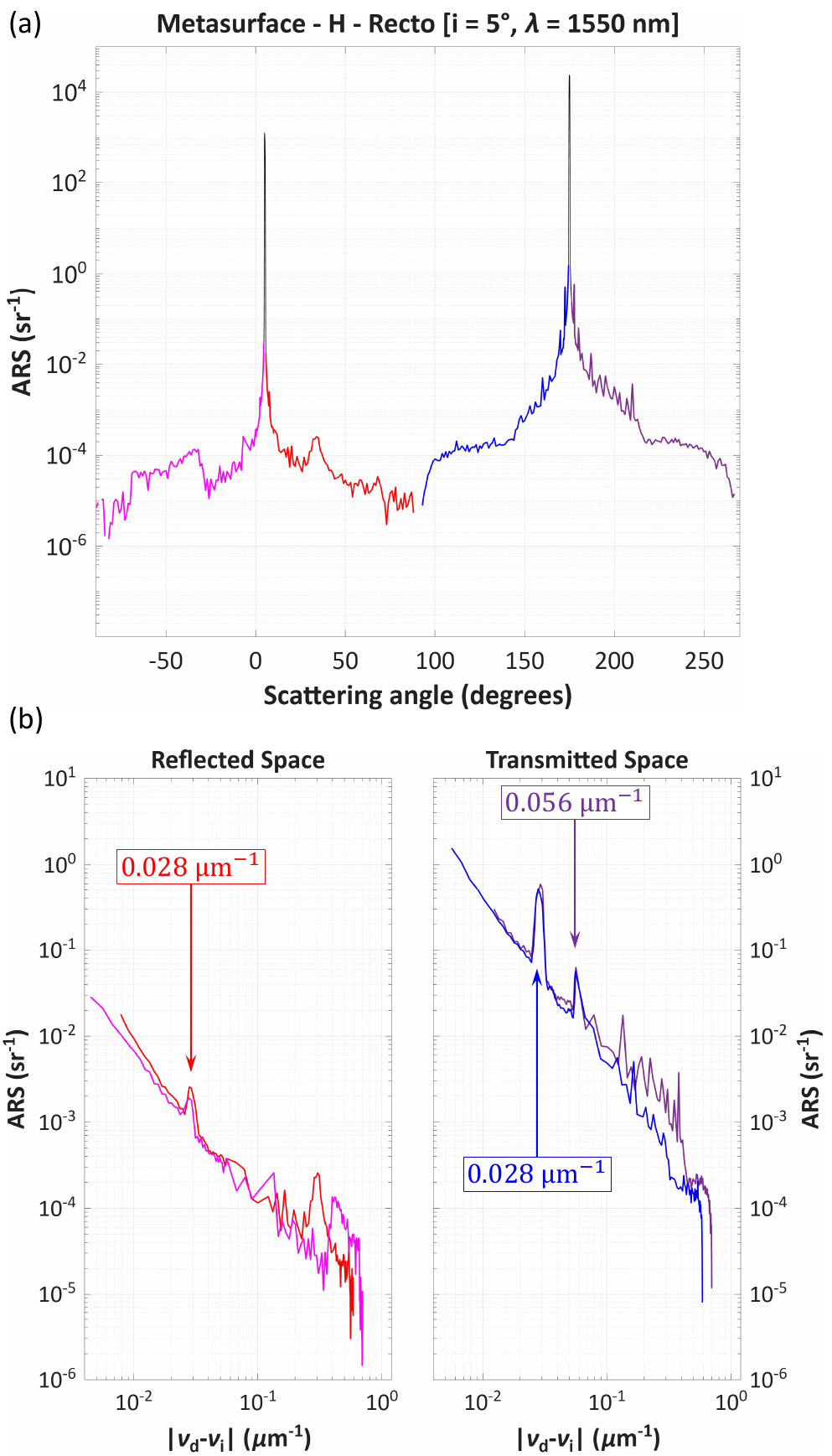}}
\caption{ARS of the metasurface recorded in the reflected (red and pink curves) and the transmitted (blue and violet curves) spaces [(a) Curves drawn in log units as a function of the scattering angle (the black curve corresponds to the specular beams) - (b) Curves drawn in log-log units in each space as a function of $|\nu_d-\nu_i|$].}
\label{fig:FSS5_H_Recto_1550_5deg_BSDF}
\end{figure}

Another way to characterize the incoherent scattering properties of this metasurface is to record the amount of light scattered by the component when illuminated close to the normal incidence (5°) by a small-diameter (3 mm) and low-divergence (0.1°) beam at a wavelength of 1550 nm (unpolarized light). This is achieved over 360° in the plane of incidence using SALSA, the Spectral and Angular Light Scattering characterization Apparatus developed by the Scattering Group at the Institut Fresnel during the past decade \cite{Lequime_SALSA:2018,Fouchier_SALSA:2020}. Figure \ref{fig:FSS5_H_Recto_1550_5deg_BSDF}a shows an example of the ARS curves recorded when the metasurface is mounted horizontally on the sample holder with the substrate facing the light beam.
Recall that the ARS is defined by the following equation:
\begin{equation}
\text{ARS}=\frac{1}{P_i}\frac{dP_s}{d\Omega}
\end{equation}
where $P_i$ is the incident light power and $dP_s/d\Omega$ is the power scattered by a unit of solid angle.
Figure \ref{fig:FSS5_H_Recto_1550_5deg_BSDF}b shows the same ARS data for reflected and transmitted spaces as a function of the absolute value of the difference between the spatial frequencies of the scattered and incident beams, $|\nu_d-\nu_i|$. We adopted this particular representation from the perturbative approach used to model the behavior of optical thin film components because, in this case, the approximate coincidence of the two curves recorded in the same space (reflected or transmitted) is a good indicator of the quality of the measurement \cite{Lequime_AOTF:2026}. In our case, the situation is different due to the presence of a metasurface. Despite this, the accordance between the curves in both half-spaces is relatively good. However, we observe some differences in behavior, particularly between $2.10^{-3}$ and $5.10^{-3}$ µm$^{-1}$ in the reflected half-space. Additionally, one peak appears in the reflected half-space at 0.028 µm$^{-1}$ and two peaks appear in the transmitted half-space, at 0.028 µm$^{-1}$ and 0.056 µm$^{-1}$, respectively. These align nicely with the modulation frequency, $\nu_3$, that appeared previously in the PSD data (see Fig. \ref{fig:MS_Roughness_PSDs}). It is impossible to observe the other three modulation frequencies identified in the same PSD data (0.00206 µm$^{-1}$, 0.00215 µm$^{-1}$, and 1.23 µm$^{-1}$) because they are not located in the optical window associated with the scattering measurement, which is defined by the following equations
\begin{equation}
\begin{aligned}
&[\nu_d-\nu_i]_{\text{min}}=\frac{\sin (i+\delta\theta)}{\lambda}-\frac{\sin i}{\lambda}=0.0056\text{ µm}^{-1}\\
&[\nu_d-\nu_i]_{\text{max}}=\frac{\sin (90°)}{\lambda}+\frac{\sin i}{\lambda}=0.70\text{ µm}^{-1}
\end{aligned}
\end{equation}
where $\delta\theta$ is the angle shift from the specular direction for which the recorded signal exceeds that defined by the instrument signature (here, $\delta\theta\approx 0.5$°). As expected, a similar peak at 0.028 µm$^{-1}$ appears on the ARS curves when the metasurface is placed vertically on the sample holder. 

\begin{figure}[h!]
\centering
\fbox{\includegraphics[width=0.7\linewidth]{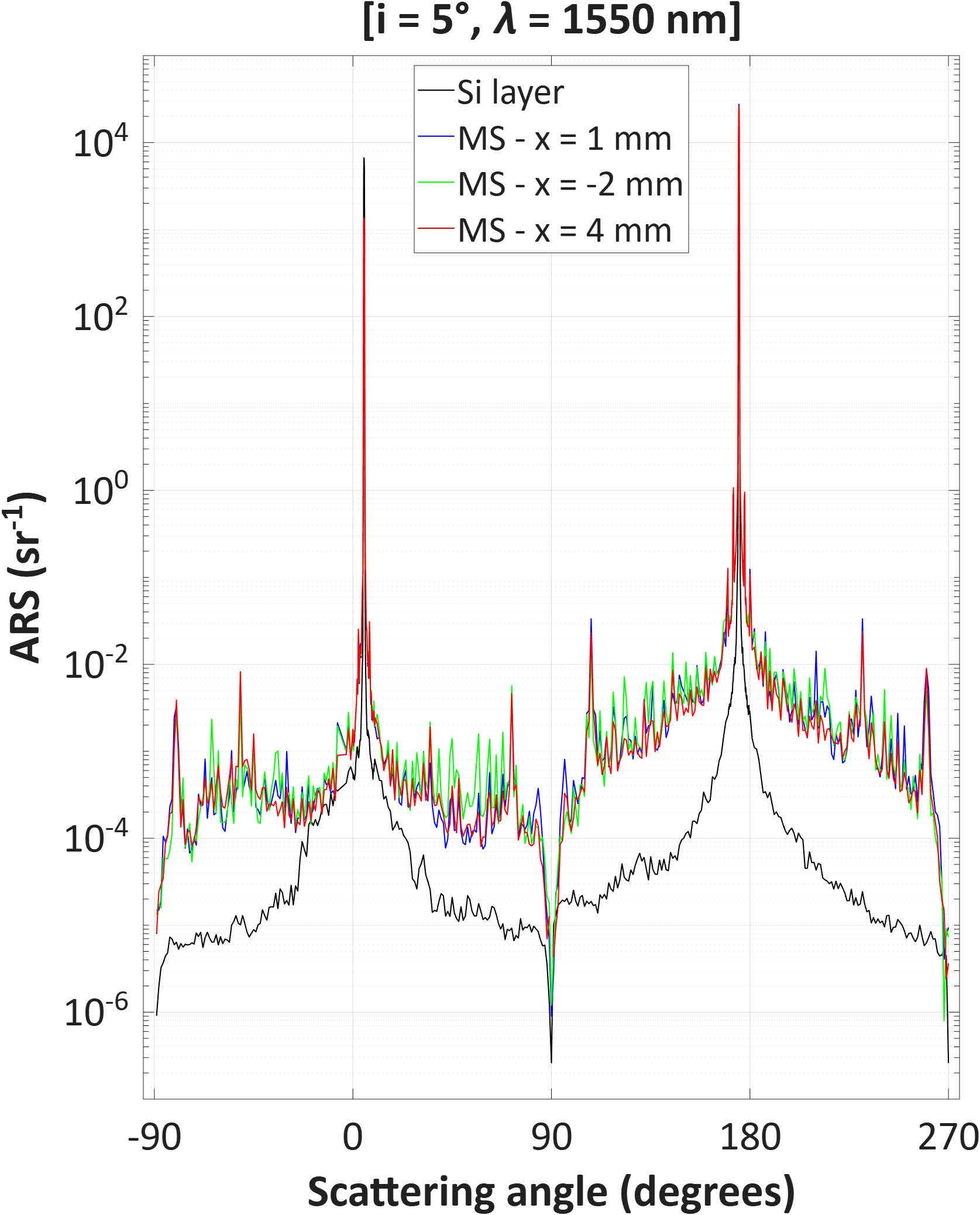}}
\caption{In blue, green, and red: ARS curves recorded at three different positions along the length of the metasurface.
In black: ARS curve recorded for a silicon layer before structuration. In all cases, the silicon layer faces the light.}
\label{fig:Si_Layer_FSS5_H_Verso_1550_5deg_BSDF_Comparison}
\end{figure}

Finally, we reversed the sample so that the metasurface faced the light and recorded the ARS curves for three different positions of the center of the illuminating beam along the length of the metasurface: $x=1$ mm, $x=-2$ mm, and $x=4$ mm (see Fig. \ref{fig:Si_Layer_FSS5_H_Verso_1550_5deg_BSDF_Comparison} with blue, green, and red curves, respectively). The three curves obtained vary little with respect to the position of the light beam along the length of the metasurface and exhibit many sharp peaks in both half-spaces. Some of these peaks have identical intensity and position for the three x-values. The shape of these ARS curves differs significantly from the one shown in Fig. \ref{fig:FSS5_H_Recto_1550_5deg_BSDF}a.
Additionally, Fig. \ref{fig:Si_Layer_FSS5_H_Verso_1550_5deg_BSDF_Comparison} shows, for comparison, the ARS curve (in black) recorded for a silicon layer deposited on a silica wafer before structuration (with the silicon layer facing the light). It would be interesting to quantify the amount of light scattered by the metasurface/substrate or layer/substrate assembly in each half-space in the incident plane with a single number. To achieve this, we introduce a new quantity: plane integrated scattering (PIS). PIS is a 1D transposition of total integrated scattering (TIS) and is defined as follows:
\begin{equation}
\text{PIS}=\int\limits_{i+\delta\theta}^{\pi/2}\text{ARS}(\theta_s)\sin(\theta_s-i)\thinspace d\theta_s
\end{equation}
It should be noted that the TIS quantity can only be defined at a zero angle of incidence. This is why the sine term is calculated here for a scattering angle corrected by the incidence. The experimental results shown in Figs. \ref{fig:FSS5_H_Recto_1550_5deg_BSDF} and \ref{fig:Si_Layer_FSS5_H_Verso_1550_5deg_BSDF_Comparison} can be summarized in Table \ref{tab:IS Table}.
\begin{table}[H]
\caption{Plane Integrated Scattering (the first item of each component faces the light).}
  \label{tab:IS Table}
  \centering
\begin{tabular}{lcc}
\hline
Component & $10^5$ PIS-R & $10^5$ PIS-T \\
\hline
Layer/Substrate & $3.3\pm 0.5$ & $8.1\pm 0.8$ \\
MS/Substrate $x=1$ mm & $44.4\pm 11$ & $325\pm 24$ \\
MS/Substrate $x=-2$ mm & $51.7\pm 1.3$ & $308\pm 15$ \\
MS/Substrate $x=4$ mm & $44.2\pm 12$ & $258\pm 9$ \\
Substrate/MS & $4.5\pm 0.4$ & $97.2\pm 22$ \\
\hline
\end{tabular}
\end{table}
As with roughness measurements using optical profilometry, we observe that texturing the silicon layer significantly increases its scattering level, particularly in the transmitted half-space. Unlike the optical profilometer, which allows each face of a component to be characterized for roughness independently, ARS recordings mix the contributions of each face with a weighting dependent on the local electric field values at the interfaces.

These initial experimental characterizations of roughness and incoherent scattering in a metasurface demonstrate the necessity of considering light scattering in the associated loss analysis of this type of component. They also reveal the ability to identify some geometric periodic characteristics of the structuring process used to manufacture the metasurface \cite{Heusinger_Ghost:2016}. These results highlight the necessity of a theoretical model capable of predicting these levels of scattering for the successful application of this planar technology to the fabrication of high-performance components.

\paragraph*{Funding.}
This work has been achieved thanks to the support of the French Centre National d’Etudes Spatiales—CNES and the company CILAS in the context of the joint laboratory LabTOP, the Virgo Collaboration, A*MIDEX foundation for the funding of GRAVITERM project (No. AMX-22-RE-AB-091), and Agence Nationale de la Recherche for the funding of X-LOSM project (No. ANR-23-CE08-0027). 

\paragraph*{Acknowledgment.}
The authors would like to thank Falk Eilenberger and Ulrich Rädel for their valuable input on the metasurface fabrication process.

\paragraph*{Disclosures.}
The authors declare no conflicts of interest.

\paragraph*{Data availability.}  Data underlying the results presented in this paper are not publicly available at this time but may be obtained from the authors upon reasonable request.

\paragraph*{Supplemental document}
See Supplement 1 for supporting content.

\end{document}